\documentclass[11pt,letterpaper]{article}
\usepackage[T1]{fontenc}
\usepackage{lmodern}
\usepackage{xcolor}
\usepackage{algorithm}
\usepackage{algpseudocode}
\usepackage[margin=0.93in,headheight=14pt]{geometry}
\usepackage{amsmath,amssymb,amsthm,booktabs,microtype,float}
\usepackage{needspace}
\usepackage[hidelinks]{hyperref}
\hypersetup{pdftitle={An O*(1.9845\textasciicircum n) Algorithm for the Permanent over Commutative Rings}}
\newtheorem{theorem}{Theorem}
\newtheorem{corollary}[theorem]{Corollary}
\newtheorem{lemma}[theorem]{Lemma}
\newcommand{\per}{\operatorname{per}}
\newcommand{\supp}{\operatorname{supp}}
\newcommand{\ost}{O^*}
\newcommand{\rate}{0.988737}
\newcommand{\size}[1]{\lvert #1\rvert}
\newcommand{\lean}[1]{\texttt{\small #1}}
\newcommand{\setn}{[n]}
\newcommand{\R}{\mathcal R}
\allowdisplaybreaks[1]
\title{An $O^*(1.9845^n)$ Algorithm for the Permanent over Commutative Rings}
\author{Zhihao Yao\\[2pt]{\normalsize New Jersey Institute of Technology}
  \and Zhiwen Wang\\[2pt]{\normalsize New Jersey Institute of Technology}
  \and Sichao Liu\\[2pt]{\normalsize Independent Researcher}}
\date{}
\begin{document}
\maketitle

\begin{abstract}
We give a deterministic algorithm for computing the permanent of an $n\times n$
matrix over any commutative ring with identity. It uses
$\ost(2^{\rate n})$ ring operations and yields uniformly constructible
algebraic branching programs of the same asymptotic size.
The algorithm builds on Curticapean's dynamic program for the
Binet--Minc identity. We charge small blocks according to their sizes
and large blocks a fixed amount. Using three different size cutoffs
and corresponding budgets, we show that every partition fits at
least one budget. For the main parameters, Lean verifies the size
and correctness of the graph that adds whole blocks and exact integer
recovery on binary inputs. We give separate proofs of the row-by-row
construction, the uniform time bound and a second choice of parameters
with smaller counters.
\end{abstract}

\section{Introduction}

The permanent of a square matrix is the sum,
over all permutations of its columns, of the products obtained by selecting one entry from each row and column.
The determinant weights these
products by the signs of the permutations. The permanent adds them
all with coefficient one. For instance,
\[
  \per\begin{pmatrix}a&b\\c&d\end{pmatrix}=ad+bc .
\]
More generally, let $X=(X_{av})_{a,v\in\setn}$ be a matrix over a
commutative ring $\R$ with identity, where $\setn=\{1,\ldots,n\}$.
Writing $S_n$ for the permutations of $\setn$, we have
\[
  \per X=\sum_{\pi\in S_n}\prod_{a=1}^n X_{a,\pi(a)} .
\]
The empty permanent is one. For a zero-one matrix, take the rows and
columns as the two vertex classes of a bipartite graph, joining row $a$
to column $v$ when $X_{av}=1$. The integer permanent counts perfect matchings, since a
permutation contributes one exactly when all its chosen edges are present.

The usual subset dynamic program processes the rows in order and remembers the
set of columns used so far. It has one state for each of the $2^n$
subsets of columns. To use fewer states, we can allow a column to be
chosen more than once and cancel the unwanted terms later. The
Binet--Minc identity does this by grouping rows into blocks whose
members must choose the same column.

Curticapean~\cite{cur} forms small blocks immediately and postpones
the formation of large blocks,
thereby constraining the number of
postponed blocks. We also use the sizes of the small blocks. The
first row of each such block is prescribed, so a singleton costs
no row choices and a pair costs one. We charge these choices and
the postponed blocks to a common budget. With three different
budgets we can cover every partition of the rows.

\subsection{Main result}
Our implementation, parameter certificates, and Lean formalization
are available on Zenodo~\cite{artifact}.
Our algorithm makes no tests on matrix entries, and we can therefore
specify all its arithmetic once we know the matrix order $n$. An \emph{algebraic branching program} (ABP)
records the computation as a directed acyclic graph with a source
and a sink. Parallel edges are allowed. In an \emph{elementary} ABP,
each edge is labeled by $0$, $1$, $-1$ or an entry $X_{av}$.

Give the source value one. In topological order, each other vertex
sums the values at its predecessors multiplied by the corresponding
edge labels, once for each incoming edge. The value at the sink is
therefore the sum over source-to-sink paths of the products of their
labels. For the two-by-two example, two paths with labels $(a,d)$
and $(b,c)$ suffice. A program of size $s$, counting vertices and
edges, uses $O(s)$ additions, subtractions and multiplications in $\R$.

Theorem~\ref{thm:main} bounds both the size of this graph and the time
needed to construct it from $n$ alone. We write $\ost$ to suppress
polynomial factors in $n$.
The exponent $\rate$ is obtained by minimizing an upper bound
on the weighted cost per row across the three strategies,
as described in Section~\ref{sec:search}.

\begin{theorem}[Uniform construction]\label{thm:main}
Given only the matrix order $n$, a deterministic algorithm constructs
an elementary ABP of size $\ost(2^{\rate n})$
in $\ost(2^{\rate n})$ bit operations. The same program computes
$\per X$ for every $n\times n$ matrix $X$ over every commutative ring
with identity. In particular, $\ost(2^{\rate n})$ ring operations suffice.
\end{theorem}

Since $2^{\rate}\approx 1.984447<1.9845$, our result improves
the exponential base from $2-10^{-40}$ in Curticapean's
algorithm~\cite{cur} to less than $1.9845$.
For binary matrices, the matching
interpretation bounds the answer between zero and $n!$. We can thus
recover the integer answer from a single evaluation modulo a power
of two larger than $n!$.

\begin{corollary}[Exact counting]\label{cor:binary}
The permanent of an $n\times n$ binary matrix can be computed
exactly and deterministically in $\ost(2^{\rate n})$ bit time
and space.
\end{corollary}

After reviewing the Binet--Minc identity in Section~\ref{sec:background},
we partition its terms among the three strategies in
Section~\ref{sec:assign}. Sections~\ref{sec:dp} and~\ref{sec:count}
give the dynamic program and bound its number of states. Section~\ref{sec:cost} constructs the program and
accounts for the polynomial factors. Section~\ref{sec:cert} gives
the parameter calculations and the scope of the formal proof.

\section{Background and previous work}\label{sec:background}

\subsection{Bounds for the permanent}

Ryser's inclusion--exclusion formula uses $O(n2^n)$ ring operations and
can be evaluated in polynomial space~\cite{ryser}.
For matrices with integer entries of polynomial bit length,
Li~\cite{li} gives a $2^{n-\Omega(\sqrt n)}$-time algorithm
for computing the permanent.

Curticapean~\cite[Theorem 1.1]{cur} gives a uniform
$\ost((2-10^{-40})^n)$ algorithm over commutative rings.
The accompanying Lean formalization~\cite{anc} verifies an
earlier construction with ABP size $\ost(2^{0.999994 n})$.
This construction assigns each partition to the first cutoff
whose test it passes, with a separate class for partitions
that pass no test. We adapt this construction by charging both
direct and deferred blocks against a common budget. Our three
strategies cover every partition without requiring a separate
residual class.

A separate interpolation method computes the permanent in
subexponential time for rational matrices whose entries have
polynomial bit length and whose rows and columns each contain
$O(1)$ nonzero entries~\cite{oai,od}.
Let $m_0$ count the nonzero entries. In the factorization of
\cite[Sections 4 and 6]{od}, distinct nonzero positions receive distinct
intermediate coordinates. Thus the intermediate dimension $N$ is at least
$m_0$. At $\ell=\Theta(\log n/\log\log n)$ special points the rank bound
on the correction is $N/\ell^{100}$. For $m_0=\Theta(n^2)$ this upper bound
eventually exceeds $n$. The estimate therefore gives no useful rank
saving in the dense case.

\subsection{A signed sum over partitions}

Return to the two-by-two matrix. If each row chooses a column
independently, the sum of products is $(a+b)(c+d)$. Both rows choose
the same column in the two terms $ac$ and $bd$. Subtracting them gives
\[
  ad+bc=(a+b)(c+d)-(ac+bd).
\]
The first product corresponds to two singleton blocks of rows. The
subtracted sum corresponds to one block containing both rows. For
larger matrices the same idea requires a coefficient for each possible
block size.

Let $\mathcal P_n$ denote the set of partitions of $\setn$ into nonempty
blocks. Write $\mu(u)=(-1)^{u-1}(u-1)!$ for $u\ge1$. The Binet--Minc
identity~\cite{minc} is
\begin{equation}\label{eq:bm}
 \per X = \sum_{P\in\mathcal P_n}
  \prod_{B\in P}\left(\mu(\size B)\sum_{v=1}^n\prod_{a\in B}X_{av}\right).
\end{equation}
We call the column $v$ chosen by a block $B$ its \emph{center}.
Different blocks may choose the same center. To see why
\eqref{eq:bm} holds, fix a map from rows to columns. A partition contributes to
its weight precisely when each block lies in one fiber, the set of
rows sent to a particular column. We can sum over the partitions of
each fiber independently.

For a block of $u$ rows there are $(u-1)!$ cyclic orders, each with
sign $(-1)^{u-1}$. Hence $\mu(u)$ is the signed count of cycles on
these rows. Partitioning a fiber of size $k$ and choosing a cycle on
each block gives a permutation of its $k$ rows. The sum of the signs
is one for $k=0,1$ and zero for $k\ge2$, by pairing permutations with
their products by a fixed transposition.
Only bijections contribute to the sum.
This
argument works over the integers and hence over $\R$.

\subsection{Forming a block or deferring it}

Expanding~\eqref{eq:bm} literally would require visiting every
partition. Curticapean's dynamic program shares work among partitions
by fixing a cutoff $r$. At the least uncovered row, it can form a
\emph{direct} block by choosing up to $r-1$ other uncovered rows.
Alternatively, it can mark that row with a column and leave the row
for a \emph{deferred} block of size greater than $r$. The matrix entry
for a marked row is multiplied in at once. Later, only the number of
marked rows in each column is needed to sum over their possible
groupings.

The first row of a direct block is forced. Suppose, for example, that
three direct blocks cover six rows and no rows have been marked.
The first three rows must already be covered, since each block starts
at the least uncovered row. Only the other three covered rows need
to be specified. This gives at most $\binom{n-3}{3}$ possible
covered sets. If instead we form six
singletons, the only possible set is $\{1,\ldots,6\}$. For any cutoff
at least six, both cases have used zero large blocks. A test based
only on that count misses the difference.

\section{Assigning a partition to a strategy}\label{sec:assign}

A strategy specifies a cutoff and a test for admitting a partition.
We require that every partition pass at least one test
(Lemma~\ref{lem:cover}) and that each strategy retain few enough
states (Lemma~\ref{lem:slice}).
Larger budgets allow each strategy to admit more partitions,
whereas smaller budgets reduce the number of states that each
strategy must retain.
We can satisfy both because different
strategies may admit different partitions.

\subsection{A common budget for the two kinds of blocks}

Write $q_r(P)$ for the number of blocks of $P$ larger than $r$.
In Curticapean's test the allowance for such blocks is $\alpha_r n$.
Strategy $i$ instead has a budget $H_i$. It charges $D_i$ for each
deferred block and a total of $C_i(P)$ for the direct blocks.
During the computation let $K_i$ be the charge already incurred on
direct blocks and let $s$ count the columns with at least one marked
row. Each such column needs at least one deferred block. This gives
a test even before we know the final number of blocks.

\begin{table}[H]
\centering
\small
\renewcommand{\arraystretch}{1.13}
\begin{tabular*}{\linewidth}{@{}l@{\extracolsep{\fill}}cc@{}}
\toprule
 & Curticapean's work~\cite[Sections 4.2--4.3]{cur} & This paper\\
\midrule
Partition admitted if & $q_r(P)\le\alpha_r n$ & $C_i(P)+D_iq_{r_i}(P)\le H_i$\\
State retained if & $s\le\alpha_r n$ & $K_i+D_i s\le H_i$\\
Assignment & largest admissible cutoff & first admissible strategy\\
\bottomrule
\end{tabular*}
\caption{Partition admission, state retention and assignment rules.}
\label{tab:admission}
\end{table}

An integer charge $x$ represents a factor $2^{x/M}$ in the state
bound. Our target is $2^{Gn/M}$ up to polynomial factors. In
Section~\ref{sec:count}, strategy $i$ incurs a factor $2^{A_i n/M}$
before accounting for block choices. This leaves $(G-A_i)n$ units
of charge for those choices.

A direct block receives a credit $L_i$ for its forced first row
and pays $W_i$ per additional row. Unused credit expires when the
block closes. The charge and budget are
\begin{equation}\label{eq:fee}
 f_i(u)=
 \begin{cases}
   \max\{0,W_i(u-1)-L_i\}, &1\le u\le r_i,\\
   D_i, &u>r_i ,
 \end{cases}
 \qquad H_i=(G-A_i)n .
\end{equation}
Thus $C_i(P)=\sum_{B\in P,\,\size B\le r_i} f_i(\size B)$.
We take $r_i$ to be the last size at which the direct charge
is at most the deferred charge. Equivalently,
\begin{equation}\label{eq:crossing}
  r_i=1+\left\lfloor\frac{D_i+L_i}{W_i}\right\rfloor,
  \qquad W_i(r_i-1)-L_i\le D_i<W_i r_i-L_i .
\end{equation}
In particular, the charges are nondecreasing even across the cutoff.

\subsection{The three strategies}

For Theorem~\ref{thm:main} we take $M=10^6$, $G=988737$ and run
all three strategies in Table~\ref{tab:prices}. Larger cutoffs come
with smaller budgets. Only the proof uses the last three columns.
The parameters $c_i,z_i$ enter the state count, and $p_i/M$ is a
weight in the coverage argument. Section~\ref{sec:search} explains
how we chose these values by minimizing a bound on the cost per row.

\begin{table}[H]
\centering
\small
\setlength{\tabcolsep}{3pt}
\begin{tabular*}{\linewidth}{@{}c@{\extracolsep{\fill}}rrrrrrrr@{}}
\toprule
 & \multicolumn{2}{c}{Cutoff and budget} &
 \multicolumn{3}{c}{Block charges} &
 \multicolumn{2}{c}{State bound} & Coverage\\
\cmidrule(lr){2-3}\cmidrule(lr){4-6}\cmidrule(lr){7-8}\cmidrule(l){9-9}
$i$ & $r_i$ & $A_i$ & $W_i$ & $L_i$ & $D_i$ & $c_i$ & $z_i$ & $p_i$\\
\midrule
1&3&333779&2891643&182374&6067577&1.13475&0.01491&21755\\
2&21&843827&367881&827753&6847924&1.77492&0.008681&110407\\
3&598&976789&46802&976788&27000000&1.96808&$10^{-8}$&867838\\
\bottomrule
\end{tabular*}
\caption{Three strategies for $G/M=\rate$. The decimals are exact rationals.}\label{tab:prices}
\end{table}

For example, row 2 gives $H_2=(988737-843827)n=144910n$.
Its direct charge is zero for sizes one through three and
$3\cdot367881-827753=275890$ for size four. At sizes 21 and 22
the direct formula gives $6{,}529{,}867$ and $6{,}897{,}748$.
The fixed charge $D_2=6{,}847{,}924$ lies between them. Thus the
cutoff is 21, and larger blocks each cost $D_2$.

\Needspace{10\baselineskip}
\noindent
The three budgets must cover partitions of every order. We can
check this one block at a time by taking a weighted average of the
three costs with the same weights for every block size.

\begin{lemma}[Coverage]\label{lem:cover}
For every $P\in\mathcal P_n$, some strategy $i$ satisfies
$\sum_{B\in P}f_i(\size B)\le H_i$.
\end{lemma}
\begin{proof}
The positive integers $p_i$ sum to $M$ and satisfy
\begin{equation}\label{eq:balance}
  \sum_{i=1}^3 p_i\bigl(A_i u+f_i(u)\bigr)\le GMu
       \qquad (u=1,2,\ldots).
\end{equation}
To check this inequality, subtract the left side from the right.
All charges are constant from size $599$ onwards, so it suffices to
check the first $599$ differences and the slope thereafter. The
minimum over these sizes is $2{,}013{,}692$, attained at
$u=3$. From $599$ onward this difference is affine with slope
$40{,}616{,}618{,}084$. Summing~\eqref{eq:balance} over $B\in P$
shows that the weighted average of $A_i n+\sum_{B\in P} f_i(\size B)$
with weights $p_i/M$ is at most $Gn$. At least one of the three
quantities is therefore at most $Gn$, as required.
\end{proof}

Assign $P$ to the first strategy whose inequality holds. To see why the
sizes of the direct blocks matter, take $n=48$ and consider
\[
  P=(22,2^{13}), \qquad P'=(22,4,2^{11}),
\]
where exponents denote multiplicities of block sizes.
Both fail the first test. Both have $q_{21}=1$, so a test based solely
on this count treats them alike. Under the second rule, replacing
two pairs by a block of size four raises the charge by $275{,}890$.
That is enough to cross the budget, since
\[
  6{,}847{,}924 < H_2=6{,}955{,}680 < 7{,}123{,}814 .
\]
Thus $P$ is assigned to strategy 2 and $P'$ to strategy 3.

\section{The dynamic program}\label{sec:dp}

We now sum the terms assigned to each strategy without listing the
partitions in its class. Run the three strategies separately. For
clarity we first add a direct block in one step, using its entire
factor in~\eqref{eq:bm} as the transition weight. Section~\ref{sec:cost}
replaces these transitions by elementary edges.

\paragraph{States.}
In strategy $i$, store the covered rows $S\subseteq\setn$, the vector
$d=(d_1,\ldots,d_n)$ of numbers of deferred rows marked with each center,
and counters $K_1,\ldots,K_i$. For each $j\le i$, $K_j$ is the sum
of $f_j$ over the direct blocks already formed, capped at $H_j+1$.
The initial state has empty $S$, all other coordinates zero and value one.
With $s=\size{\supp d}$, retain only states satisfying
\begin{equation}\label{eq:keep}
                    K_i + D_i s \le H_i .
\end{equation}
This test uses the current strategy's budget. We keep the earlier
counters so that at the end we can exclude partitions already assigned
to an earlier strategy. A retained $K_i$ is exact. An earlier counter
can stop at $H_j+1$ because all future increments are nonnegative.

\paragraph{Transitions.}
Process states in increasing order of $\size S$. If $S\ne\setn$ let
$a=\min(\setn\setminus S)$. For each choice below add the old value
times the indicated weight to the target, provided the target satisfies
\eqref{eq:keep}. Equal targets share a state.
\begin{itemize}
\item For each $B\subseteq \setn\setminus S$ with $a\in B$ and
$\size B\le r_i$, replace $S$ by $S\cup B$ and replace $K_j$ by
$\min\{H_j+1,K_j+f_j(\size B)\}$ for $j\le i$. The weight is
$\mu(\size B)\sum_v\prod_{a'\in B}X_{a'v}$.
\item For each column $v$, mark $a$ with center $v$. Insert $a$ in
$S$ and increase $d_v$ by one, with weight $X_{av}$. The counters stay
unchanged.
\end{itemize}

\paragraph{Completion.}
When every row is covered, we must still group the marked rows into
blocks. Each block uses a single center, so we can do this separately
in each column. We use the exponent of a variable $y$ to count how
many deferred blocks the grouping creates.

For $r=r_i$, let $F_r(t;y)$ be the generating polynomial of partitions
of $t$ labeled rows into blocks of size greater than $r$. Give a block of
size $u$ weight $\mu(u)y$. The block containing a distinguished row gives
$F_r(0;y)=1$ and, for $t\ge1$,
\begin{equation}\label{eq:W}
  F_r(t;y)= y\sum_{u=r+1}^t \binom{t-1}{u-1}\mu(u) F_r(t-u;y).
\end{equation}
In particular $\deg F_r(t;y)\le \lfloor t/(r+1)\rfloor$ whenever the
polynomial is nonzero. At $S=\setn$, form $Q_d(y)=\prod_v F_r(d_v;y)$.
Multiply the state value by the sum of $[y^h]Q_d(y)$ over $0\le h\le n$
that satisfy both conditions
\begin{equation}\label{eq:test}
 \begin{aligned}
     K_i+D_i h &\le H_i,\\
     K_j+D_j h &> H_j &&\text{for every }j<i .
 \end{aligned}
\end{equation}
The second line is strict. Equality would assign the partition to an
earlier strategy. Add the resulting contributions over full states
and strategies.

\paragraph{Example.}
Take $n=10$ and strategy 1. Suppose two rows form direct singletons
and the other eight are marked at one center. Then $K_1=0$ and $s=1$.
Since $r_1=3$, the eight marked rows can form a single block or
two blocks of four. There are $\binom{8}{4}/2=35$ unordered splits, so
\[
 Q_d(y)=F_3(8;y)=\mu(8)y+35\mu(4)^2y^2=-5040y+1260y^2 .
\]
Since $D_1\le H_1<2D_1$, the test~\eqref{eq:test} admits
$h=0$ and $h=1$. The constant term vanishes, so only the
coefficient of $y$ contributes. Replacing the number $h$ of
deferred blocks by the number $s$ of occupied centers would
also admit all 35 splits.

\paragraph{Correctness.}
The state records how many rows have been marked at each center but
forgets their identities. We must check that the forgotten information
is immaterial to the completion and that the three runs count each
term exactly once.

\begin{lemma}[Correctness of the whole-block construction]\label{lem:correct}
The sum returned by the three strategies equals~\eqref{eq:bm}.
\end{lemma}
\begin{proof}
Fix a partition with a center for each block and take its assigned
strategy $i$. At the least uncovered row the partition forces either
its whole direct block or one mark at its specified center. The
other rows of a deferred block are marked individually
when their turns come. This gives a unique history once we expand the
center sums on direct transitions.

At every stage of the computation, at least $s$ deferred blocks
are required, i.e., one for each occupied center.
The direct charges incurred so far are at most their
final sum. Hence the history passes~\eqref{eq:keep} at every step.
For each $j\le i$, every deferred block costs exactly $D_j$, since
$r_j\le r_i$. A completion with $h$ blocks therefore passes
\eqref{eq:test} exactly when the resulting partition belongs to strategy
$i$. Capping preserves all these comparisons.

Within a column, the marked rows are distinguishable, and their entries
have already been multiplied along the path.
The remaining signed sum for each column $v$ depends only on
the number $d_v$ of marked rows. Since these rows can be
partitioned independently across columns, multiplying the
corresponding generating polynomials yields
$Q_d(y)=\prod_v F_r(d_v;y)$. The remaining computation therefore
depends only on the stored state, allowing us to merge histories
that reach the same state.
Every centered partition contributes its full weight
in precisely one strategy.
\end{proof}

\Needspace{16\baselineskip}
\section{Counting the states}\label{sec:count}

The expensive part of a state is the pair $(S,d)$ of a covered set
and a vector of marks. Bounding their ranges separately would lose
the benefit of the budget. For example, each new occupied column
uses some of the budget that could otherwise pay for choosing rows
of direct blocks. We count the two components together.

Fix a strategy of index $i$. Drop its subscript on the parameters and
write $\log$ for $\log_2$. We use $c$ to bound the choices of rows
and a factor $z$ for each occupied column.
We require $1<c<2$ and $0<z<1$.

Table~\ref{tab:prices} uses integer bounds on four logarithms. We
round $W,D$ and $A$ up and the credit $L$ down so that the charges
cover the factors in the count. Specifically,
\begin{equation}\label{eq:logs}
\begin{aligned}
 A/M &\ge \log c+\log\bigl(1+z/(c-1)\bigr),&
 W/M &\ge -\log(c-1),\\
 L/M &\le \log c,& D/M &\ge -\log z .
\end{aligned}
\end{equation}
Section~\ref{sec:cert} gives the rational checks for these inequalities.

We group histories by the numbers of forced starts and freely
chosen rows, as in the six-row example of Section~\ref{sec:background}.
There are at most $(n+1)^2$ such pairs of counts.

\begin{lemma}[Counting covered sets and marks]\label{lem:slice}
Fix the number $b$ of direct blocks begun and the number $t$ of rows
added to direct blocks after their first rows. At most $2^{Gn/M}$
distinct pairs $(S,d)$ occur among retained histories with these $b,t$.
The bound also holds with one partially grown direct block, charged at
its current size.
\end{lemma}

\begin{proof}
Put $m=\sum_v d_v$. There are $m+b$ marks and block starts, each of which
must take the least uncovered row. By induction the first $k$ rows
are covered after the $k$th such step.
Since $\size S=m+b+t$, for fixed $d,b,t$ the number of possible sets
$S$ is at most
\begin{equation}\label{eq:bin}
  \binom{n-m-b}{t}\le c^{n-m-b}(c-1)^{-t}.
\end{equation}
Indeed, the term $\binom{n-m-b}{t}(c-1)^t$ in the expansion of
$(1+(c-1))^{n-m-b}$ is at most the entire sum.

Each direct block of current size $u$ pays at least $W(u-1)-L$.
Summing and applying~\eqref{eq:keep} gives
\[
    Wt-Lb\le K_i\le (G-A)n-Ds .
\]
Consequently~\eqref{eq:logs} implies
\[
 c^{-b}(c-1)^{-t}
 \le 2^{(Wt-Lb)/M}
 \le 2^{(G-A)n/M} z^s .
\]
Inserting this in~\eqref{eq:bin} and summing over $d$ gives the claim,
since
\[
 \sum_{d\in\mathbb N^n} c^{-\sum_v d_v} z^{\size{\supp d}}
   = \left(1+z\sum_{a\ge1}c^{-a}\right)^n
   = \left(1+\frac{z}{c-1}\right)^n
\]
and $c^n(1+z/(c-1))^n\le 2^{An/M}$. Here $\mathbb N$ includes zero.
Extending the sum to all count vectors only increases the bound.
\end{proof}

The lemma explains the form of~\eqref{eq:fee}. In base-two logarithms,
one extra row costs $-\log(c-1)$ and starting a direct block saves
$\log c$. Dropping a negative net cost keeps the running total
nondecreasing. The factor $z$ pays for each occupied center. Taking the
cost $D$ for each deferred block suffices since there are at least
as many blocks as occupied centers.

\subsection{The counter ranges}\label{sec:counters}

The numbers $b,t$ are used only in the proof. Summing the preceding
bound over their possible values counts every state at least once.
It remains to count the possible values of the stored counters. For the three strategies together, the number
of counter tuples, including the strategy index, is bounded by
\begin{equation}\label{eq:P}
 \begin{split}
 P(n)={}&(H_1+1)+(H_1+2)(H_2+1)\\
        &+(H_1+2)(H_2+2)(H_3+1).
 \end{split}
\end{equation}
Each earlier test has one extra value for overflow. The current test
cannot overflow in a retained state. In particular $K_3\le 11948n$.
Substituting the parameters from Table~\ref{tab:prices}
into $H_i=(G-A_i)n$ gives
\[
(H_1,H_2,H_3)=(654958,144910,11948)n.
\]
It gives
$[n^3]P(n)=1{,}133{,}984{,}247{,}243{,}440$.

\section{Uniform construction and evaluation}\label{sec:cost}

To prove Theorem~\ref{thm:main}, we must turn the weighted transitions
into elementary edges and account for the time needed to find the
reachable states. We first reduce the number of transitions leaving
each state. We then show how to represent all integer weights.

\subsection{Growing a direct block one row at a time}\label{sec:increment}

A direct transition in Section~\ref{sec:dp} enumerates subsets of size
up to 598. Although this is polynomial work per state, the degree is
large. Following Curticapean~\cite{cur}, we choose the additional rows
one at a time. The different orders in which we can choose them supply
the factorial in $\mu(u)$.

A state is either closed or has an open block of size $u$ and center
$v$. At a closed state one may mark a row as before or open a block by
taking the least uncovered row $a$ and choosing $v$. Opening covers
$a$ with weight $X_{av}$ and costs zero. At an open state one may
close the block with weight one. If $u<r_i$, one may instead add any
uncovered row $a$ with weight $-X_{av}$. Update the counters by
\[
 K_j\gets\min\{H_j+1,K_j+f_j(u+1)-f_j(u)\}\qquad (j\le i).
\]
Apply~\eqref{eq:keep} after every step. Process states in increasing
order of $\size S$, with open states before closed states of the same
cardinality. Only full closed states use~\eqref{eq:test}.

The set $S$ does not distinguish the rows of the open block from
those of closed blocks. Two histories may therefore meet even though
they are growing different blocks. We justify adding their values at
that point and check the multiplicity of the paths that remain.

\begin{lemma}[Merging histories]\label{lem:merge}
Within a fixed strategy, two histories with the same
$(S,d,K_1,\ldots,K_i)$ and the same block status (closed or open with size $u$ and center $v$)
have identical legal continuations, including their edge weights,
budget decisions and terminal multiplier. Between closed states, the
incremental paths for a direct block $B$ at center $v$ have total weight
$\mu(\size B)\prod_{a\in B}X_{av}$ whenever the whole-block transition
is retained.
\end{lemma}

\begin{proof}
After every step, $S$ contains exactly the rows used so far and $d$
counts the marked rows at each center. Each $K_j$ is the sum of the
charges for all closed direct blocks and the open block at its current
size, capped at $H_j+1$. This invariant holds at the source. Marking leaves the counters
unchanged. Opening adds zero charge,
extension increments telescope to $f_j(u)$, and closing preserves the sum.
Capping is consistent because $\min(h,\min(h,x)+y)=\min(h,x+y)$
for $y\ge0$.

In a nonterminal closed state $S$ determines the next row. In an open state the
candidate extensions are precisely the rows outside $S$ if $u<r_i$,
and closing is always allowed. For each choice the stored data determine
the edge weight, the next state and the test~\eqref{eq:keep}. At a full
closed state $d$ determines $Q_d$, and the counters determine the
accepted coefficients in~\eqref{eq:test}. Induction on the remaining
steps gives identical weighted continuations. Distributivity therefore
allows the incoming values to be added before taking the next step.

Fix a starting closed state and a retained block $B$ of size $u$.
Its first row is the least uncovered row. Each ordering of the other $u-1$ rows gives
one path that closes this block. All intermediate charges are at most
the final charges and $d$ is unchanged, so all these paths survive.
Conversely, the successive differences of covered sets recover the
order, even when paths share later vertices. Each of the $(u-1)!$ paths contributes
$(-1)^{u-1}\prod_{a\in B}X_{av}$. Summing first over orders and then
over centers recovers the whole-block transition of Section~\ref{sec:dp}.
\end{proof}

The open flag, size and center together have at most
$1+n\min(n,598)$ possibilities. By Lemma~\ref{lem:slice} and
\eqref{eq:P}, the number of states over all three strategies is at most
\begin{equation}\label{eq:V}
 V=(n+1)^2\bigl(1+n\min(n,598)\bigr)P(n)\,2^{Gn/M}.
\end{equation}
This bound is $O((n+1)^6 2^{Gn/M})$. Each state has at most $2n+1$
outgoing transitions, including a possible terminal edge.

Algorithm~\ref{alg:permanent} summarizes the row-by-row
construction and evaluation of the three weighted graphs.
We write $K=(K_1,\ldots,K_i)$ for the counter vector and
$\sigma$ for the block status. A closed state has
$\sigma=\bot$, whereas an open state has $\sigma=(u,v)$,
where $u$ is the current block size and $v$ is its center.
Let $e_v$ denote the $v$th standard unit vector.

\begin{algorithm}[!t]
\caption{Row-by-row computation of the permanent}
\label{alg:permanent}
\small
\noindent\textbf{Input} An $n\times n$ matrix $X$ over $\R$ and the three strategies
from Table~\ref{tab:prices} or Table~\ref{tab:small}.\\
\textbf{Output} The permanent of $X$.\par
\smallskip
\noindent\textsc{Emit}$(q',w)$ discards the move if $q'$ fails~\eqref{eq:keep}.
Otherwise, it creates $q'$ in $G_i$ if new and adds an edge of weight $w$
from $q$ to $q'$, retaining all parallel edges.\par
\smallskip
\noindent
\begin{tabular}{@{}r@{\quad}l@{}}
1 & \textbf{for} $i=1,2,3$ \textbf{do}\\
2 & \quad Initialize $G_i$ with source $(\varnothing,0,0,\bot)$ and no terminal weights.\\
3 & \quad \textbf{for each} reachable state $q=(S,d,K,\sigma)$ in increasing order of $|S|$, open first on ties, \textbf{do}\\
4 & \qquad \textbf{if} $\sigma=\bot$ and $S=[n]$ \textbf{then}\\
5 & \qquad\quad Form $Q_d(y)=\prod_v F_{r_i}(d_v;y)$ and sum $[y^h]Q_d(y)$ over $h$ satisfying~\eqref{eq:test}.\\
6 & \qquad\quad If this sum is nonzero, record it as the terminal weight $w_q$ of $q$.\\
7 & \qquad \textbf{else if} $\sigma=\bot$ \textbf{then}\\
8 & \qquad\quad $a\gets\min([n]\setminus S)$, \quad $S'\gets S\cup\{a\}$\\
9 & \qquad\quad \textbf{for each} $v\in[n]$ \textbf{do}\\
10 & \qquad\qquad \textsc{Emit}$((S',d,K,(1,v)),X_{av})$\\
11 & \qquad\qquad \textbf{if} $r_i<n$ \textbf{then} \textsc{Emit}$((S',d+e_v,K,\bot),X_{av})$\\
12 & \qquad \textbf{else} \quad Let $(u,v)=\sigma$.\\
13 & \qquad\quad \textsc{Emit}$((S,d,K,\bot),1)$\\
14 & \qquad\quad \textbf{if} $u<r_i$ \textbf{then}\\
15 & \qquad\qquad $K'_j\gets\min\{H_j+1,K_j+f_j(u+1)-f_j(u)\}$ for $1\le j\le i$\\
16 & \qquad\qquad \textbf{for each} $a\in[n]\setminus S$ \textbf{do}\\
17 & \qquad\qquad\quad \textsc{Emit}$((S\cup\{a\},d,K',(u+1,v)),-X_{av})$\\
18 & \quad Evaluate the state values $V_q$ on $X$ in topological order with source value one.\\
19 & \quad $T_i\gets\sum_q w_q V_q$ over states with recorded terminal weights.\\
20 & \textbf{return} $T_1+T_2+T_3$
\end{tabular}\par
\smallskip
\noindent\textit{Note.}
Test~\eqref{eq:keep} uses the number of occupied centers as a
lower bound on the number of deferred blocks.
Test~\eqref{eq:test} uses the actual deferred block count $h$
to select the first admissible strategy. Line 11 omits marking
when $r_i\ge n$ because no block can then exceed the cutoff.
\end{algorithm}

\subsection{Integer constants and bit costs}
We assume a random-access machine on which the cost of reading
or writing a word is linear in the combined bit lengths of
the word and its memory address.

Generate only reachable states, in the order just described. With
$B=O((n+1)\log(n+2))$ bits we can store a state, its address, or a
signed integer of magnitude at most $n!$. This follows for addresses
by taking logarithms in~\eqref{eq:V}.
We use a balanced search tree to merge equal states.
Each lookup or insertion requires $O(\log(V+1))=O(B)$
comparisons and memory accesses, each costing $O(B)$
bit operations. Copying and updating a state and computing
its support also take at most $O(B^2)$ bit operations.

Precompute binomial coefficients by Pascal's recurrence, and the
factorials by successive multiplications. For each cutoff, tabulate
\eqref{eq:W} through $t=n$. There are $O((n+1)^2)$ coefficients and
at most $n$ summands per coefficient. Multiplying the at most $n$
factors of $Q_d$ by ordinary convolution costs $O((n+1)^3)$ integer
operations per terminal. All products have degree at most
$\sum_v d_v/(r_i+1)\le n$. Selecting coefficients costs $O(n+1)$
further operations.

The absolute weights of all allowed partitions on $t$ labels sum to
at most $t!$, by the cycle interpretation of~\eqref{eq:bm}. The same
bound applies to partial sums in~\eqref{eq:W}, since choices of the
distinguished block are disjoint. For any partial product over centers
the corresponding bound is $\prod_v d_v!\le n!$. Hence $O(B)$ bits
suffice throughout the computation of terminal weights.

An integer terminal weight needs $O(B)$ elementary edges. Starting
from the incoming path value, build consecutive doubles by pairs of
parallel unit edges and send the selected powers to the sink with the
appropriate sign. Split each weight $-X_{av}$ into two edges. Connecting
the three sources and sinks gives a single ABP of size $O(V(n+1+B))$.
Evaluating it in topological order uses a linear number of ring
operations. With schoolbook integer multiplication, construction takes
\begin{equation}\label{eq:time}
 O\bigl(n^2+V(n+1)^3B^2\bigr)
\end{equation}
bit operations, including the search trees and the expanded labels.
This proves Theorem~\ref{thm:main}.

For Corollary~\ref{cor:binary}, read all $n^2$ bits and compute
$k=\lfloor\log_2(n!)\rfloor+1$ by integer arithmetic. Evaluate over
$\mathbb Z/2^k\mathbb Z$. Since $0\le\per X\le n!<2^k$, the least
nonnegative representative is the answer. Bound~\eqref{eq:time} still
holds. Storing the expanded graph and all vertex values takes
$O((V(n+1+B)+(n+1)^2)B)$ bits including the tables. One can evaluate
each signed terminal weight directly modulo $2^k$, reducing this to
$O((V(n+1)+(n+1)^2)B)$ bits. There is no interpolation, derivative calculation or
Chinese remainder reconstruction.

\Needspace{16\baselineskip}
\section{Certificates and verification}\label{sec:cert}

Inequality~\eqref{eq:balance} ensures coverage, and the logarithmic
bounds~\eqref{eq:logs} control the number of states. We describe how
we found the parameters and how to check both conditions independently
of the search.

\subsection{Finding and checking the charges}\label{sec:search}
For fixed charges, choosing weights $p_i/M$ in~\eqref{eq:balance}
amounts to minimizing the largest weighted cost per row over all
block sizes. If we allow real weights this is a linear program.
We first searched over real costs $w>0$ and $d>0$, putting
$c=1+2^{-w}$ and $z=2^{-d}$. Before integer rounding the cost per row
of a block of size $u$ is
\[
  \log_2\!\left(c\left(1+\frac{z}{c-1}\right)\right)
  +\frac{\min\{d,\max\{0,w(u-1)-\log_2 c\}\}}{u}.
\]
The search also allowed $d=\infty$, meaning that all blocks are direct.
A linear program on a grid of $(w,d)$ pairs used sizes $1$ through $80$
and the limit at infinity. Refining the grid near points of positive
weight gave two groups with finite $d$ and one with $d=\infty$.

The artifact preserves the search and its output. The script
\lean{search/tables.py} reconstructs the rational witnesses from these
groups. It rounds the parameters outwards in~\eqref{eq:logs}, with the
extra units of slack specified in the script. To choose the weights it
first leaves the third direct cost uncapped. From size 22 on, each cost
per row then has the form $a+b/u$. It suffices to check sizes through 22
and the limit, so the script can solve this smaller linear program
by rational vertex enumeration. It rounds the first two weights to
multiples of $1/M$ and gives the remainder to the third strategy.

For the third rule we use $z_3=10^{-8}$ and
$D_3=M\lceil-\log_2 z_3\rceil=27M$ in Table~\ref{tab:prices}.
Capping the third direct charge at $D_3$ can only decrease the left
side of~\eqref{eq:balance}. At sizes 598 and 599 the uncapped charges
are $26{,}964{,}006$ and $27{,}010{,}808$, respectively. Thus
\eqref{eq:crossing} gives 598, just as it gives 3 and 21 for the first
two rules. The fixed cutoff makes whole-block enumeration polynomial.

Finally, the script rounds the largest weighted cost per row up to
the nearest integer. For the resulting charges the value used in
Theorem~\ref{thm:main} is
\[
 G=\left\lceil\max_{1\le u\le599}
 \sum_{i=1}^3\frac{p_i}{M}
       \left(A_i+\frac{f_i(u)}{u}\right)\right\rceil=988737.
\]
For $u\ge599$ the charges are constant, so the weighted cost per row
decreases. This check needs no optimality assumption about the search.

\paragraph{Rational inequalities.}
To check~\eqref{eq:logs}, write $x=2^a y$ with $1\le y<2$ and integer $a$. For
$1\le y\le2$, set $v=(y-1)/(y+1)$. Summing the first twenty terms of
the series for $2\operatorname{arctanh}v$ gives
\[
 0\le\ln y-2\sum_{j=0}^{19}\frac{v^{2j+1}}{2j+1}
   \le\frac{2v^{41}}{41(1-v^2)} .
\]
Use the same bounds for $\ln 2$, reversing endpoints when multiplying
by a negative $a$. After multiplication by $M\ln 2$ the four tests
in~\eqref{eq:logs} use only rational interval endpoints. The smallest
certified margin in Table~\ref{tab:prices} is greater than $0.08$ in
these units. The same check gives
$G\ln 2<M\ln(1.9845)$ for these parameters.

\Needspace{18\baselineskip}
\subsection{A second choice with smaller counters}\label{sec:smaller}

The scale $M=10^6$ permits fine rounding but makes the counters
large. The coefficient of $n^3$ in~\eqref{eq:P} is the product
$(G-A_1)(G-A_2)(G-A_3)$. Reducing the scale by a factor of 100
should therefore reduce this coefficient by roughly a factor of
$100^3$. The question is how much this costs in the exponent.

\noindent
\begin{minipage}{\linewidth}
Table~\ref{tab:small} gives the new charges and weights for $M=10^4$.
We keep $r_i,c_i,z_i$ from Table~\ref{tab:prices}. For the third
rule the direct charge at size 598 is now $270226$, so we round
the deferred charge up to $270300$ to keep the cutoff at 598.

\begin{table}[H]
\centering
\begin{tabular}{@{}crrrrrr@{}}
\toprule
$i$ & $A_i$ & $W_i$ & $L_i$ & $D_i$ & $p_i$ & $G-A_i$\\
\midrule
1&3338&28917&1823&60676&218&6551\\
2&8439&3679&8277&68480&1104&1450\\
3&9768&469&9767&270300&8678&121\\
\bottomrule
\end{tabular}
\caption{Replacement integers for $M=10^4$ and $G=9889$.
Multiplying the last column by $n$ gives the three budgets $H_i$.
This choice gives $\ost(2^{0.9889 n})$ ring operations.}\label{tab:small}
\end{table}
\end{minipage}

For these integers the minimum slack in~\eqref{eq:balance} over
sizes 1 through 599 is $26{,}470$, and the subsequent slope is
$4{,}078{,}956$. The rational interval test above again verifies
\eqref{eq:logs}. Thus the same proof applies with the following
tradeoff between the exponential base and the counter bound.

\begin{table}[H]
\centering
\small
\begin{tabular}{@{}lrrrr@{}}
\toprule
Parameters & $M$ & $G/M$ & $2^{G/M}$ (rounded) & $[n^3]P(n)$\\
\midrule
Table~\ref{tab:prices} & $10^6$ & $0.988737$ & $1.984447$ & $1{,}133{,}984{,}247{,}243{,}440$\\
Table~\ref{tab:small} & $10^4$ & $0.988900$ & $1.984671$ & $1{,}149{,}372{,}950$\\
\bottomrule
\end{tabular}
\caption{Exponential base and leading coefficient of the counter bound.}
\label{tab:tradeoff}
\end{table}

The ratio of about $986{,}611$ applies only to the leading coefficients
of the counter bound~\eqref{eq:P}. It measures neither reachable
states nor running time. The larger base makes Table~\ref{tab:small}
asymptotically weaker.

\subsection{Scope of the formal proof}
Our formal verification uses Lean version 4.34.1 and builds
on version 1.0.1 of Curticapean's formalization~\cite{anc}.
It checks the whole-block construction of
Section~\ref{sec:dp} for Table~\ref{tab:prices}. In particular, it
proves the budget invariant for reachable states, zero continuation
upon rejection, the first-accepting partition identity, the Binet--Minc
sum and the expansion into elementary labels. It also identifies the
terminal integer at every reachable full state with the coefficient
sum in~\eqref{eq:test} and proves recurrence~\eqref{eq:W}.

The theorem \lean{Permanent.explicit\_abp} gives a single graph for
all commutative rings with identity at each order $n$, with
\begin{equation}\label{eq:lean}
 \size{V_{\rm ABP}}+\size{E_{\rm ABP}}
 \le 14\cdot40\cdot603\cdot654958^3
      (n+1)^{607}\,2^{\rate n}.
\end{equation}
The degree 607 comes from enumerating whole blocks. For
each strategy the proof allows $(n+1)^2(654958n+2)^3 2^{\rate n}$
states. Per state it allows $(r_i+1)(n+1)^{r_i}+n^2+3$ choices
including graph overhead, with an expansion factor at most
$18n^2+5n+17$ per choice. Bounding their product by
$40\cdot603(n+1)^{602}$ and including the sources and sinks yields
\eqref{eq:lean}.

Our Lean formalization verifies the size and correctness of
the algebraic branching programs, as well as the modular
recovery of the exact permanent in Corollary~\ref{cor:binary}.
The construction time, incremental implementation, resource
bounds in Section~\ref{sec:cost}, and smaller certificate
are established by the mathematical proofs in this paper.

\Needspace{15\baselineskip}
\subsection{Finite checks of the implementation}

\paragraph{Verifying individual strategies.}
Each of the three strategies computes a signed contribution
to the permanent. Errors in assigning partitions to strategies
may cancel when these contributions are added together, leaving
the final result unchanged. We therefore verify the contribution
of each strategy separately.

Let $J_n$ be the all-ones matrix of order $n$. For $J_{10}$ each
permutation has weight one, so the answer must be $10!$. In the
partition sum~\eqref{eq:bm}, a block of size $u$ has weight $10\mu(u)$
because it has ten possible centers. The three subtotals depend on how
Table~\ref{tab:prices} assigns the partitions of the ten rows.

For instance, consider a partition with block sizes $(8,2)$. The
first strategy defers the larger block and forms the pair directly, at cost
$D_1+W_1-L_1=8{,}776{,}846$. The second forms both blocks directly,
at cost $7W_2-L_2=1{,}747{,}414$. Both costs exceed the respective
budgets $6{,}549{,}580$ and $1{,}449{,}100$. The third rule charges zero. Choosing the pair determines the entire
partition. The contribution to the third sum is therefore
\[
   \binom{10}{2}\bigl(10\mu(8)\bigr)\bigl(10\mu(2)\bigr)
   =45\cdot100\cdot7!=22{,}680{,}000 .
\]

The other terms can be grouped in the same way. Let $m_u$ be the
number of blocks of size $u$. There are 42 solutions in nonnegative
integers to $\sum_{u=1}^{10}u m_u=10$. For each solution, all set
partitions with those sizes go to the same strategy. Their combined
contribution is
\[
  \underbrace{\frac{10!}{\prod_{u=1}^{10}\bigl((u!)^{m_u}m_u!\bigr)}}_
      {\text{number of set partitions}}
  \ \underbrace{\prod_{u=1}^{10}(10\mu(u))^{m_u}}_
      {\text{weight of each partition}} .
\]
The denominator removes the order within each block and the order
among blocks of equal size. Adding each contribution to the first
strategy that can afford it gives
\[
   \underbrace{43{,}601{,}891{,}200}_{\text{strategy 1}}
   \;+\;\underbrace{(-43{,}620{,}942{,}400)}_{\text{strategy 2}}
   \;+\;\underbrace{22{,}680{,}000}_{\text{strategy 3}}
   =3{,}628{,}800=10! .
\]

Only partitions consisting of one block of size eight and
one block of size two exceed the budgets of both strategies
1 and 2. These $\binom{10}{2}=45$ partitions account for the
entire contribution of strategy 3. The large positive and
negative subtotals illustrate the cancellation inherent in
the Binet--Minc identity~\eqref{eq:bm}.

\paragraph{Numerical and symbolic checks.}
We tested our implementation with both sets of parameters
given in Tables~\ref{tab:prices} and~\ref{tab:small}.
For all $66{,}067$ binary matrices of orders zero through four,
both parameter sets produced the same permanent modulo the
chosen modulus as direct enumeration of permutations and
Ryser's formula.

For each matrix order $n=5,\ldots,10$, we tested twelve
structured matrices and five pseudorandom matrices generated
with a fixed seed, including matrices with negative entries.
This yielded $6\times17=102$ test matrices. For each matrix
and each parameter set, we compared our results with those
obtained from Ryser's formula, both over the integers and
modulo $2$, $6$, $97$, and $1024$.

To verify the contribution of each strategy separately,
we also enumerated all set partitions directly using the
parameters in Table~\ref{tab:prices}. This additional check
covered the $4\times17=68$ test matrices of orders five
through eight and the all-ones matrices $J_9$ and $J_{10}$.

\paragraph{Acknowledgments.}
OpenAI's GPT-6.3 Astra assisted with the construction, the mathematical
arguments, the Lean development, the computational checks and the
preparation of the manuscript.
This work was supported in part by a grant of access to OpenAI models through the ChatGPT for Academic Researchers program.


\clearpage
\begin{thebibliography}{9}
\bibitem{cur}
Radu Curticapean.
\emph{Get Permanent Results Faster by Counting Stars}.
\href{https://arxiv.org/abs/2611.03636v1}{arXiv:2611.03636v1},
2 November 2026.

\bibitem{anc}
Radu Curticapean.
\emph{Lean companion to Get Permanent Results Faster by Counting Stars}.
Version 1.0.1, 2 November 2026.
\href{https://arxiv.org/src/2611.03636v1}{Ancillary sources with arXiv:2611.03636v1}.

\bibitem{artifact}
Zhihao Yao, Zhiwen Wang, and Sichao Liu.
\emph{An $O^*(1.9845^n)$ Algorithm for the Permanent over
Commutative Rings: Implementation and Formal Verification}.
Version 1.0.0, Zenodo, 2026.
\href{https://doi.org/10.5281/zenodo.25140059}
{doi:10.5281/zenodo.25140059}.

\bibitem{li}
Baitian Li.
Counting Perfect Matchings and Hamiltonian Cycles Faster.
\emph{ICALP 2026}, LIPIcs 374, article 138, 2026.
\href{https://doi.org/10.4230/LIPIcs.ICALP.2026.138}{doi:10.4230/LIPIcs.ICALP.2026.138}.

\bibitem{minc}
Henryk Minc.
Evaluation of permanents.
\emph{Proceedings of the Edinburgh Mathematical Society}
22(1), 27--32, 1979.
\href{https://doi.org/10.1017/S0013091500027760}{doi:10.1017/S0013091500027760}.

\bibitem{od}
Ryan O'Donnell.
\href{https://www.cs.cmu.edu/~odonnell/some_eth_false_exposition.pdf}
{\emph{Some exposition of ``The Exponential Time Hypothesis Is False''}}.
30 October 2026.

\bibitem{oai}
OpenAI.
\href{https://github.com/openai/math/tree/main/preprints/The-Exponential-Time-Hypothesis-is-False-October-25-2026}
{\emph{The Exponential Time Hypothesis is False}}.
OpenAI Math Release preprint, 25 October 2026.

\bibitem{ryser}
Herbert J. Ryser.
\emph{Combinatorial Mathematics}.
Carus Mathematical Monographs 14, Mathematical Association of America, 1963.
\end{thebibliography}
\end{document}